\documentclass[]{aa}   
\usepackage{natbib}
\bibpunct{(}{)}{;}{a}{}{,}
\usepackage{xcolor}
\usepackage{float}
\usepackage{appendix}
\usepackage{graphicx}
\usepackage{txfonts}
\usepackage{booktabs}

\begin{document} 
 
   \title{ASTRAS: Advanced stacking techniques revisiting astronomical spectroscopy}
   \author{M. Rossati\inst{1,2}\corrauth{micol.rossati@inaf.it}
        \and 
          M. Scodeggio\inst{2}\corrauth{marco.scodeggio@inaf.it}
        \and
          A. Gargiulo\inst{2}\email{adriana.gargiulo@inaf.it}
            \and
          P. Franzetti\inst{2}\email{paolo.franzetti@inaf.it}
            \and
           M. Fumana\inst{2}\email{marco.fumana@inaf.it}
          }
   \institute{ 
               Como Lake Center for Astrophysics (CLAP), DiSAT, Università degli Studi dell’Insubria, via Valleggio 11, I-22100 Como, Italy
         \and
           INAF - Istituto di Astrofisica Spaziale e Fisica Cosmica Milano, Via Alfonso Corti 12, I-20133 Milano, Italy
             }
   \date{Received ..., 2026; accepted ..., 2026}
  \abstract
 {Many cosmological spectroscopic surveys prioritize obtaining large sets of redshift measurements over obtaining the high-quality spectra needed to reconstruct galaxy properties, such as the mean stellar age and star formation history. To derive these properties, astronomers have to resort to spectra stacking, median averaging many individual spectra, and often grouping together galaxies based just on their stellar mass. This inevitably leads to the mixing of galaxies with different properties within the resulting groups, reducing the usefulness of the stacked spectra analysis.}
  {To remove this limitation, we propose a new ‘partitioning+stacking’ technique: ASTRAS, an ensemble of machine learning  methods capable of optimizing the ‘traditional’ procedure, leading to the creation of homogeneous partitioning groups, and of a set of stacked spectra that accurately sample the distribution of galaxy properties being analysed.}
  {The core of ASTRAS consists of a set of partitioning algorithms, used to divide the input sample into homogeneous groups, to obtain one stacked spectrum for each group. Among the best performing algorithms we list KMeans and the recently proposed BKM+, capable of producing equally populated partitioning groups. ASTRAS is then completed with a fast spectra stacking stage, and an SED fitting stage, used to evaluate the quality of the stacked spectra.}
  {We tested ASTRAS on a simulated dataset of 10\,000 early-type galaxies, to have full control over the comparison between input data and output results. We confirm the capability of ASTRAS in producing stacked spectra that correctly reproduce the different star formation histories used to create our simulated input dataset, with a data handling pipeline capable of producing results in quasi real-time on a laptop computer.
  We therefore consider ASTRAS to be a significant improvement in the field of galaxy spectroscopic measurements, and galaxy property reconstruction, which could be applied to improve the analysis of most spectroscopic datasets.}
  {}

   \maketitle
   \nolinenumbers

\section{Introduction}
\label{sec_intro}

Large extra-galactic spectroscopic surveys, with target samples comprising from tens of thousands to millions of galaxies, have revolutionized observational cosmology and large-scale structure studies over the last two decades. Most of the surveys with a redshift coverage beyond that of the SLOAN Digital Sky Survey \citep[as described in][]{SDSS_XII} were primarily designed to maximize the number of secure redshift measurements, enabling statistical investigations of galaxy clustering, large-scale structure, and cosmological parameters, rather than detailed studies of galaxy evolution. Among the most recent such projects we can list the VIPERS survey, as described in \cite{VIPERS_DR2}, the DESI survey, as described in \cite{DESI_DR1}, or the Euclid spectroscopic survey, as described in \cite{Euclid}, while a notable exception to this trend is represented by the much smaller samples observed by the VANDELS and LegaC surveys, as described in \cite{VANDELS} and \cite{LegaC}, respectively. 

Since reliable redshift determinations generally require spectra with a significantly lower signal-to-noise ratio (S/N) than those needed for the measurement of galaxy physical properties, the resulting spectra samples are often insufficient for robust determinations of quantities such as stellar population age, metallicity, star formation history, or gas-phase abundances for each individual galaxy. Some detailed discussion about the S/N requirement for these measurements is presented, for example, in \cite{Gallazzi2005} and \cite{Gallazzi2009}, where a claim is presented that spectra with S/N per pixel values in the range from 20 to 50 are really needed to obtain accurate estimates for these parameters. Even higher S/N are necessary to study variations in the initial mass function of the galaxy populations \citep[see, for example,][]{LaBarbera2013}. As a consequence, the astronomical community has accumulated over the years an enormous legacy of spectroscopic datasets that are ideally suited for cosmological applications, but whose scientific exploitation for galaxy evolution studies has so far remained only partial. Their enormous statistical power, combined with modern analysis techniques, offers the opportunity to recover physical information that has remained largely unexplored, substantially extending the scientific return of observations originally designed for cosmological applications. 

The standard solution adopted by the astronomical community to overcome the limited S/N of individual spectra has been spectral stacking. By combining the spectra of galaxies with similar properties, stacking increases the effective S/N of the resulting spectra, making it possible to measure physical quantities that would otherwise remain inaccessible.
Historically, this approach was developed for relatively small galaxy samples, where the limited number of available objects naturally restricted the complexity of the partitioning strategy used to group together similar galaxies. In most studies, galaxies were grouped according to a single parameter, most commonly stellar mass. Recent examples of this basic partitioning, limited to galaxy samples extracted from large spectroscopic surveys, include the works of \cite{Calabro2022}, \cite{Bevacqua}, \cite{li2025}, and \cite{Zhou2025}. This relatively simple partitioning schema represented a reasonable compromise for modest-sized datasets, where increasing the dimensionality of the stacking parameter space would rapidly lead to poorly populated bins and insufficient S/N in the resulting stacked spectra. However, such coarse partitioning inevitably mixes within any single group galaxies that may differ significantly in the physical properties of interest, averaging out intrinsic variations and limiting the ability of stacked spectra to trace the underlying physical trends. Whenever sample statistics allowed it, this limitation was partially addressed by introducing a second partitioning parameter, typically related to the galaxy star formation activity. Recent examples of this approach include the work of \cite{Kashino_2021}, \cite{Llerena}, \cite{Hayes_2025}, and \cite{Khoram}. While this approach better preserves the physical diversity of the galaxy population, it also introduces a new challenge. Because galaxies are not uniformly distributed throughout their parameter space, defining multidimensional bins that both preserve the desired physical information and produce stacked spectra with a comparable S/N rapidly becomes a non-trivial task.

The advent of modern spectroscopic surveys fundamentally changes the nature of the problem, with samples that include tens or hundreds of thousands of objects (for example, the GAMA survey, as described in \citealt{GAMA_DR4}, the aforementioned VIPERS survey, or the future MOONS survey; \citealt{MOONS}), or even millions of objects (e.g. the aforementioned SDSS, DESI, and \textit{Euclid}, or the upcoming \textit{Roman} Telescope\footnote{see \url{https://science.nasa.gov/mission/roman-space-telescope/roman-for-scientists/}} and WAVES/4MOST\footnote{see \url{https://wavesurvey.org}} spectroscopic surveys) becoming standard astronomical datasets. Their unprecedented statistical power largely removes the limitations imposed by small samples, making it possible to partition galaxies in a much higher-dimensional parameter space before running any spectral stacking task. Operationally, therefore, the problem shifts from deciding how many bins can be afforded to identifying the optimal sample partitioning strategy. The key challenge is to group galaxies in a way that preserves the underlying physical information while maintaining a homogeneous statistical quality among the resulting groups, and consequentially also among the resulting stacked spectra. Also of importance is the speed of the overall procedure, with the goal of carrying out the partitioning plus stacking operation using algorithms that are fast enough to handle million-object samples in quasi real time. Addressing these problems is the main motivation of the present work, where we examine a number of different methodologies that can be used to partition astronomical samples while satisfying the above-mentioned requirements, and compare their performance in terms of CPU time required to run each algorithm, of the statistical homogeneity of the resulting object groups, and of the quality of the resulting stacked spectra. We argue that the procedure we propose as the solution for an optimal stacking process is sufficiently general, yet simple and fast enough to merit becoming a widespread tool capable of significantly improving the usefulness of the spectra stacking process.

The paper is organized as follows: 
In Sect. \ref{sec_astras} we describe our new model, ASTRAS, which we propose as a relatively simple solution to improve the partitioning and stacking technique. We briefly discuss its pipeline implementation, including data pre-processing, partitioning, and stacking, together with a brief discussion about the SED fitting step used to quantify the accuracy of the results produced with this method. Section \ref{sec_simulations} describes the simulated data sample used to conduct our analysis, while Sect. \ref{sec_sedfit} is dedicated to the SED fitting measurements performed on the stacked spectra, and in  Sect. \ref{sec_results} we discuss the main results of this work.

\section{A new partitioning and stacking approach: ASTRAS}
\label{sec_astras}

\subsection{Smart partitioning for a better stacking}
\label{sec_partioning}
To search for a way to circumvent the limitations in the rather common simple binning partitioning technique, we analysed a set of partitioning methods that could be used to easily divide a survey sample into separate object sets, which would be fast enough to be applied to samples containing hundredths of thousands if not millions of objects, and which would then represent a significantly improved starting point for the creation of stacked spectra. Besides a rather trivial extension of the traditional one-dimensional (1D) binning to a multi-dimensional parameter space, the other methods we analysed are based on unsupervised learning algorithms (an exhaustive review of some methods is given in \citealt{FOTOPOULOU2024100851}). We selected an ensemble of partitioning methods to test, aiming to obtain a fairly homogeneous repartition of objects among the sets, to obtain a more homogeneous set of stacked spectra from a survey sample. Common characteristic of all partitioning methods are the fact that one has to establish in advance the number of object groups into which to separate all the data (or, equivalently, the number of objects per group), and the fact that all the objects in the sample are grouped. This is contrary to what happens with proper clustering methods, which do not require the number of groups to be decided in advance, but which can potentially discard a fraction of the sample objects, interpreting them as diffuse background against which proper clusters of objects are detected (notice that most often partitioning and clustering algorithms are presented together in machine learning (ML) software libraries, under the ‘generic’ clustering denomination).
These partitioning algorithms form the core of our novel spectra stacking package, which we refer to as ASTRAS: Advanced stacking techniques revisiting astronomical spectroscopy. 

The list of partitioning methods that we tested, the majority of them available from the Scikit-learn ML software library\footnote{see \url{https://scikit-learn.org/stable/}} \citep{scikit-learn}, includes the following: 
\paragraph{N-dimensional binning}
We included this method as an optimization for the traditional 1D binning, considering equally spaced bins in an N-dimensional parameter space, in agreement with common practice and the examples discussed in Sect. \ref{sec_intro}. More specifically in this work we consider only a three-dimensional (3D) space, with the idea of avoiding the effects of the so-called curse of dimensionality, which can lead to sparsely populated or even mostly empty bins when the dimensionality of the parameter space being partitioned grows to large values. Of course the number of objects per bin can vary quite significantly, depending on the overall distribution of properties for the objects in the sample, and quite often completely empty bins can be present.

\paragraph{Scikit-learn KMeans} This algorithm divides objects by creating disjoint groups assuming them to have the same variance, trying to minimize the so called inertia.
The algorithm randomly selects the N centroid positions (these are the points acting as centres of the N clusters) and assigns each galaxy to the cluster centred on the nearest centroid. Then, the procedure is reiterated, but using as centroids the mean positions of the objects fallen inside the previous iteration clusters, and the process is repeated until the new centroids' variation is minimized, reducing the dispersion of points inside each cluster. Or more precisely, minimizing the inertia: the sum of squared distances between cluster points and their centroids.

\paragraph{Scikit-learn MiniBatchKMeans}
This algorithm is a variation on the KMeans one, where a random sub-dataset, called a ‘batch’, is used when iterating, instead of the full dataset, in order to save computational time. The quality of the output is quite similar to the one obtained with KMeans.

\paragraph{BKM+} 
Another variation on the KMeans algorithm, which works by minimizing both the variance within clusters and the difference in cluster size. This is the best algorithm, among the ones we tested, for populating clusters homogeneously. It differs from the traditional KMeans algorithm by adding a penalty term, increasing with the number of data assigned to each cluster, which acts favouring less populated clusters to get more points, until all clusters are equipopulated (see Eq. 2 in \citealt{articoloBKM}).
The BKM+ algorithm\footnote{ \url{https://cs.uef.fi/ml/software} and \url{https://github.com/uef-machine-learning/Balanced_k-Means_Revisited}} should not be confused with the Balanced k-means algorithm described in \cite{Malinen}, nor with the BKM, described in \cite{Bajard}, as these two algorithms require significantly longer times to run.\\

To increase the diversity of the set of algorithms we have tested, we also experimented with two other algorithms. Although they are not considered members of the partitioning family, they can be used nonetheless to create sets within a sample of objects. They are: 

\paragraph{Scikit-learn NearestNeighbors}
This algorithm, known as KNN, is different from all the others, because it creates overlapping objects sets, one for each object in the total sample, with the user specifying the number K of neighbours to be included within each set. Partitions are obtained considering each galaxy, and computing the distance between it and all the other galaxies within the rescaled dataset, on the basis of the partitioning features. Then, the K closest galaxies are grouped together to form a partition.

\paragraph{SOM}
Strictly speaking, self-organizing maps \citep[SOM, see][]{kohonen1981} are not a partitioning but a dimensionality reduction algorithm, working through a neural network structure, as described in \cite{Riese}. However their capability of creating sub-sets of objects that are closed together in the original multi-dimensional feature space can be used as an effective partitioning tool, and has been used for this purpose in a number of recent works \citep[see for example][]{Hemmati2019, Davidzon2022, Jafariyazani2024}. 

Both these algorithms provide partitioning results that are quite similar to the ones obtained with KMeans, but they also present limitations that make them somewhat less desirable choices than the other algorithms we tested. In particular, the KNN algorithm produces overlapping groups, which would then result in stacked spectra that are not statistically independent, significantly complicating their analysis, while also requiring much longer times to create and analyse them (because of the larger number of partitioning groups being created, one for each object in the input catalogue). The SOM algorithm performance in our testing environment is very similar to the one of the KMeans algorithm, with a similar limitation of not leading to the creation of well-balanced clusters, and the added (small) complication of not being included among the set of algorithms readily available through the Scikit-learn library. For these reasons we do not discuss their performance in detail for the remaining part of this paper.

\subsection{ASTRAS Pipeline description} 
\label{sec_pipeline}

The full ASTRAS stacking pipeline is composed of various elements that are chained together to maximally simplify the data handling, and to keep the overall execution time of the pipeline within reasonable limits (a few hours maximum) even when it is applied to large datasets, composed of many tens of thousands of objects (and their corresponding spectra). These elements are:
\paragraph{The pre-processing stage}
Most ML algorithms perform best when the data they have to process cover a rather limited range of values, possibly centred around zero. For clustering and partitioning algorithms, which need to evaluate some form of distance among the objects in the dataset, it is also mandatory to normalize the different object parameters in such a way that they all cover the same range, to avoid having one specific parameter (the one that naturally covers the largest range of numerical values) dominating the evaluation of the distances. 
For these reasons the first step of the ASTRAS pipeline, which we refer to as the pre-processing stage, includes a feature normalization step. Among the various algorithms provided by the Scikit-learn library, we have chosen to use the MinMaxScaler estimator\footnote{see \url{https://scikit-learn.org/stable/modules/generated/sklearn.preprocessing.MinMaxScaler.html}}, which rescales and translates each one of the features, to map the original values into the 0 to 1 range. 
The main reason for this specific re-scaling choice is in the fact that it simplifies considerably the construction of the simple binning partitions: having all features consistently spanning the 0 to 1 value range makes the creation of equally spaced bins in all dimensions of the partitioning space a trivial task that does not require any adjustment when switching to different datasets.  
Before the features normalization step it is generally very important to run some form of outlier detection and removal step, because the presence of outliers can severely compromise the normalization results. Notice that we consider as outliers either bad measurements still present in the input catalogue (such as feature measurements with an extremely low S/N) or missing values that have been encoded using some impossible to measure numeric value, as is often the case in astronomical catalogues. The MinMaxScaler is particularly sensitive to the presence of outliers, because of the fixed 0 to 1 range of output values it produces. In the data processing exercise that we describe in this work, however, the outlier removal step is not necessary, because our mock dataset does not contain any bad or missing measurements.

\paragraph{The partitioning stage}
As described in Sect. \ref{sec_partioning}, we selected a group of ML unsupervised clustering techniques to perform the sample partitioning, prior to the spectra stacking step. We stress the usage of partitioning algorithms, and not clustering ones, in order to avoid to lose objects that might be classified as background (i.e. objects that do not belong to any cluster).
In detail, we tested the KMeans, MiniBatchKMeans, and BKM+ partitioning algorithms, plus SOM and KNN. We also included a 3D regular binning schema, obtained by dividing the parameter space defined by stellar mass, D4000, and rest-frame NUV-r colour into equally spaced bins (hereafter referred to as 3D binning). Finally, as a reference case, we considered the traditional 1D stellar-mass binning, using five equally spaced mass bins. This choice mirrors the subdivision adopted along each individual dimension of the 3D grid, allowing us to isolate the effect of extending the partitioning from one to three dimensions while keeping the binning resolution fixed. The 1D case therefore serves as a baseline against which the benefits and limitations of the higher-dimensional regular binning can be directly assessed. Since our simulated mock galaxy catalogue is entirely composed of early-type galaxies (see Sect. \ref{sec_simulations} for details), the choice of the partitioning parameters includes the galaxy stellar mass, plus two parameters that are known to be valuable in measuring the age of old stellar populations: the D4000 break \citep[see][]{Kauffmann} and the rest-frame NUV-r colour \citep[see for example][]{Arnouts2013}. To facilitate a direct comparison between the results obtained with the different partitioning algorithms, we used these same three parameters for all the partitioning algorithms we tested, with the exception of the 1D binning case.  

\paragraph{The spectra stacking stage}
The simulated noisy spectra (see Sect. \ref{sec_simulations} for details) of all galaxies from a given group identified within the partitioning stage are combined together to create a stacked spectrum, with the aim of obtaining a high-S/N spectrum which is representative of the spectroscopic properties of all galaxies in the group. 
The stacking procedure is loosely based on the IRAF \citep{IRAF} NOAO/onedspec package \texttt{scombine}, but it is written entirely in Python, taking advantage of Numpy vectorization capabilities to speed-up the spectra scaling and combination processes. 

\paragraph{The SED fitting stage}
The final stage of the ASTRAS pipeline is, at the moment, a relatively simple SED fitting procedure, based on a nearest neighbour search technique (once again the algorithm is taken from the Scikit-learn library). The parameters used for the search are a subset of Lick indices (see Sect. \ref{sec_sedfit}), which are evaluated on the stacked spectra and on a set of reference templates (see Sect. \ref{sec_simulations} for details) using the pyLick software package \citep{Borghi2022a}\footnote{see \url{https://gitlab.com/mmoresco/pylick}}. Once the nearest neighbour search has identified the template with Lick indices most closely matching the ones measured on the stacked spectrum, we assume that the template physical parameters, primarily the age of the stellar population and the timescale of the star formation activity, provide a reliable description of the mean physical properties of the galaxies in the selected partitioning group.

\section{The simulated data sample}
\label{sec_simulations}
We tested the ASTRAS pipeline performance on simulated data, created to represent a somewhat realistic output of a spectroscopic survey that observed a medium-sized (say tens of thousands of objects) sample of galaxies. Specifically, we simulated a sample of early-type galaxies that share two main physical properties: they follow a well-defined linear relation between stellar mass and the age of the stellar population \citep[see for example][]{Thomas2002}, and they are divided into two separate groups with respect to the timescale of their past star formation activity \citep[see for example][]{Moutard}. Since the purpose of this work is only to demonstrate the capability of the ASTRAS pipeline, and not to carry out a full scientific analysis on a galaxy sample, it was decided to limit the sample simulation to cover only  optical rest-frame measurements, for both the photometric and the spectroscopic simulated data.

\begin{figure}[ht]
   \centering
\includegraphics[width=\hsize]{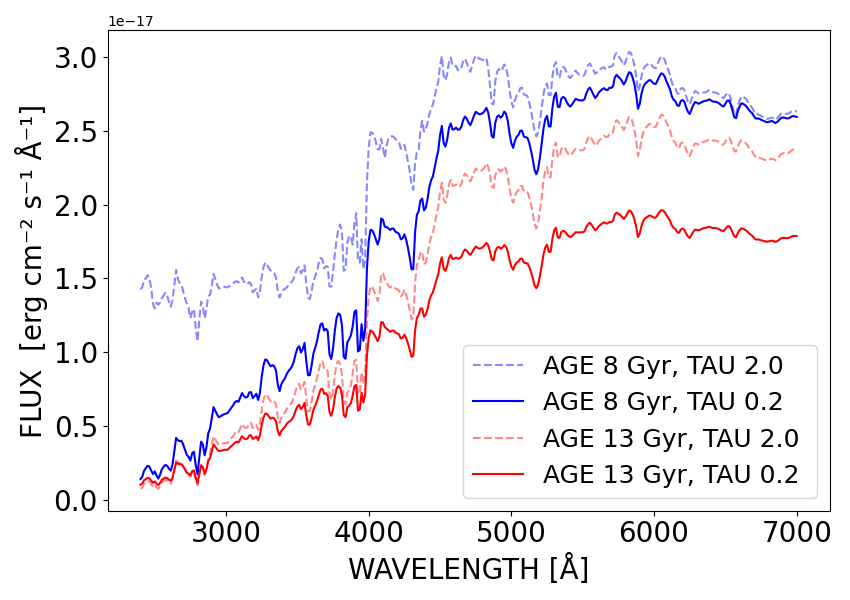}
\caption{Simulated templates spectra for age of 13 and 8 Gyr and tau of 0.2 and 2.0 Gyr. Here all spectra are normalized to a common flux between 2500 and 3000 Angstrom, except for the topmost spectrum being plotted, in order to avoid overcrowding in the plot.}\label{confronto_templates}
\end{figure}

The simulated observations were created starting from a set of 37500 galaxy spectral templates generated using the GOSSIP SED fitting code \citep{Franzetti_2008} starting from PEGASE2 stellar population synthesis models \citep{fioc1999pegase2metallicityconsistentspectralevolution}. These templates are characterized by two main parameters: age and tau. The age represents the time elapsed since the ‘formation’ of the galaxy, i.e. the time since star formation activity began, while tau represents the timescale of that star formation activity. More specifically, each galaxy SFH is modelled ‘a la Sandage’, as described in Eq. (3) of \cite{Gavazzi_2002}, where SFR rises from zero to a maximum and it decreases exponentially afterwards, and tau represents the time it takes the SFR to start from zero and reach its peak value. The full set of available templates covers age values between 0.1 and 15 Gyr, with a 0.1 Gyr step, and tau values between 0.1 and 25 Gyr, with a 0.1 Gyr step.
Out of the full set of templates we extracted a limited subset containing 100 ones, with the age of the stellar population in the range between 8 and 13 Gyr, and evenly split among tau values of 0.2 and 2.0 Gyr. After assigning to each simulated object a randomly chosen stellar mass value, in the range between $10^{9.0}$ and $10^{11.5}$ solar masses, a stellar population age was associated with it on the basis of a simple linear relation, with the more massive galaxies being older than the less massive ones. The extremes of the linear relation are so defined:
\begin{itemize}
    \item minimum mass and age: a log stellar mass of 9.0 solar masses and an age of 8.0 Gyr;
    \item maximum mass and age: a log stellar mass of 11.5 solar masses and an age of 13.0 Gyr.
\end{itemize}
Consequently, this relation can be expressed in a formula as
\begin{equation}
    age = 2 \cdot\log\left(\frac{M}{M_\odot}\right)-10.
\end{equation}
In Fig. \ref{confronto_templates} we plot four of these template spectra, selected to show a comparison that includes two age values (8 and  13 Gyr, respectively) at the opposite ends of the simulated range, and the two tau values used for the simulations, limited to the wavelength range between 2500 and 7000 \AA.
Spectroscopic observations were simulated to primarily cover the optical rest-frame portion of the spectrum (2500-7000 Angstrom). Each selected template was resampled to obtain a resolution of 300, representative of many cosmological spectroscopic surveys, and then random Gaussian noise was added to the resulting flux values. For the photometry, each selected template was integrated under the response curve of each one of the most commonly used photometric filters (NUV, u, g, r, i, z, J, H, Ks), and then random Gaussian noise was added to the resulting magnitude values. For each selected template, 100 different spectroscopic noise realizations were produced, to create a set of 10\,000 simulated galaxy observations, and different sets were obtained by varying the amount of noise injected into the ‘observed’ spectra and magnitudes. Three levels of noise, corresponding to uncertainties of 0.01, 0.02, and 0.03 mag, were simulated for the photometric data, and five levels, corresponding to an average S/N of 100, 50, 20, 10, and 5, were simulated for the spectroscopic data. All data in a given set have the same noise level. Magnitudes derived from the simulated noisy spectra were used to derive rest-frame colour estimates, including the NUV-r colour used in the partitioning stage, whereas Lick indices were measured on both the noisy spectra and the noiseless templates, to be used in the partitioning stage (the D4000 flux ratio, measured on the noisy spectra) and in the SED fitting stage. Finally, all values of the arbitrarily assigned stellar mass were perturbed by adding a Gaussian uncertainty with a one-sigma amplitude of 0.15 dex in logarithmic value, before using them in the partitioning stage.

\section{SED fitting measurements on the stacked spectra}
\label{sec_sedfit}
To quantitatively demonstrate the performance of our novel sample partitioning approach in reproducing the true distribution of physical properties in our simulated early-type galaxy sample, we used a rather simple SED fitting procedure to reconstruct galaxy properties from the stacked spectra created on the basis of the partitioning output.
This procedure relies on the measurement of a subset of Lick indices on both the super-set of 37500 galaxy spectral templates, described in Sect. \ref{sec_simulations}, and on the stacked spectra themselves. Given the wavelength range covered by the simulated spectra, the measurements include the CaII K, CaII H, D4000, Hdelta A, G4300, Hgamma A, Hbeta, Mgb, and NaD indices, and were carried out using the pyLick Python package \citep[see][]{Borghi2022a}.

The SED fitting procedure was designed to identify just the best fitting template for each stacked spectrum, without any attempt to derive a full probability distribution of the fit results, primarily for speed reasons, and was carried out using the nearest neighbour search algorithm from the Scikit-learn Machine Learning Python library. From the best fitting template we derived the stellar population age and SFH timescale tau associated with the stacked spectrum, which can be compared with the average value for these two properties, computed over the set of galaxies that are inside the partitioning group used to create the spectrum. 

\section{Results}
\label{sec_results}

In this section we report the results obtained analysing our mock datasets of passive galaxies at z=0, consisting of a set of 10,000 simulated galaxies, repeatedly ‘observed’ with different levels of spectroscopic and photometric noise. They were partitioned on the basis of logarithmic stellar mass, 4000 Angstrom Break and rest-frame NUV-r colour.

\begin{figure}[H]
\centering
\includegraphics[width=0.51\textwidth]{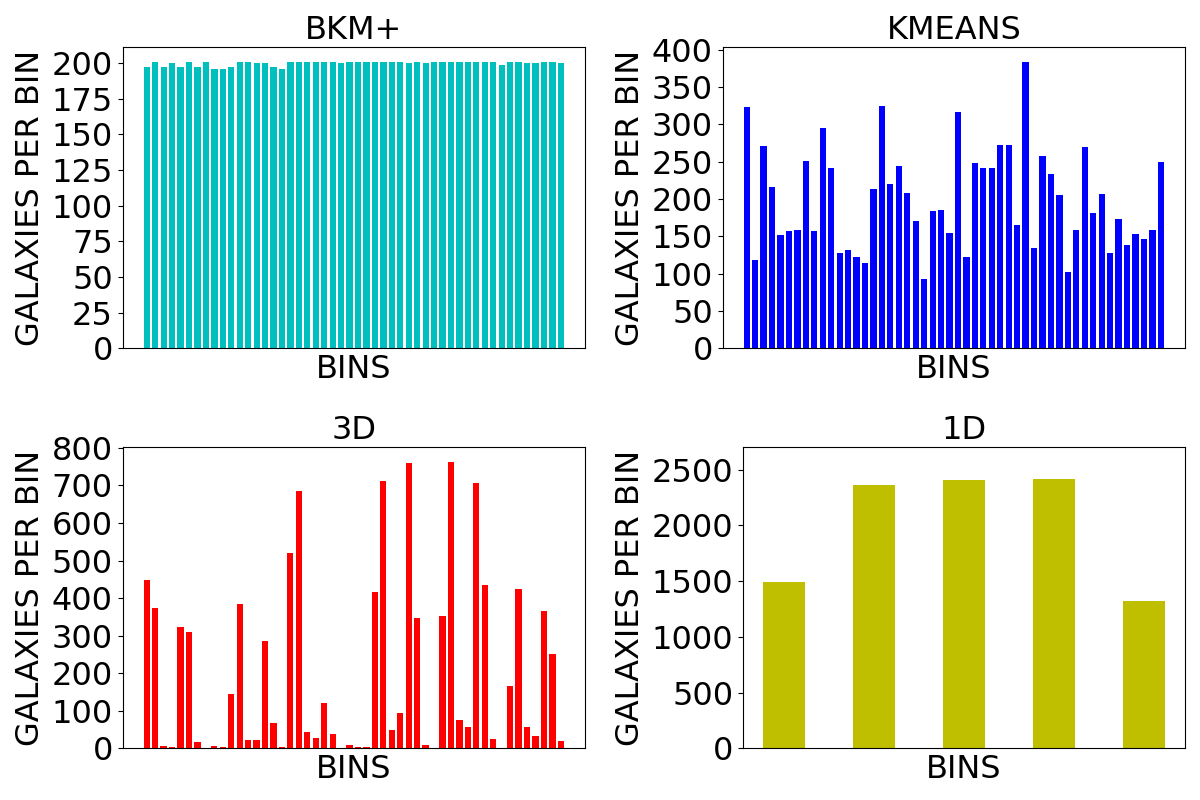}
\caption{Number of galaxies falling inside each bin or partitioning group, for one of our mock galaxy datasets, with spectroscopic S/N of 10 and photometric accuracy of 0.02 mag, limited to the BKM+, KMeans, 3D, and 1D binning partitionings. For the 3D binning results, only the 50 non-empty bins are shown.}\label{clusters_density}
\end{figure}

\subsection{Partitioning efficiency}
The main objective we are trying to reach with the ASTRAS package is the partitioning of any astronomical sample into homogeneous groups with a number of members that is under the user's control.
With the goal of creating a set of stacked spectra that all have a similar S/N, which would significantly facilitate the comparison of physical property estimates based on spectral feature measurements carried out on those stacks, having full control over the number of group members allows the stacking process to adapt to the intrinsic data quality properties of a spectroscopic dataset. In cases where the available individual spectra all have a similar S/N, resulting from observations of a sample that covers a limited magnitude range, or from observations where the spectroscopic exposure time is varied according to the targets apparent magnitude, equally populated groups would be the most appropriate partitioning strategy. In the most common case, where the observations are carried out using a fixed spectroscopic exposure time, resulting in spectra that cover a large range of S/N values, the best partitioning strategy would instead demand for the number of group members to steadily increase as a function of the relative abundance of faint members inside a group.
If instead the number of group members cannot be easily controlled, as is the case for simple equally spaced binning (irrespective of the number of the features being used), or for the majority of the partitioning algorithms we have tested, the resulting stacked spectra would be subject to extra S/N variations (besides those that might originate from variations in the S/N of the individual spectra), resulting from the large variations in the number of stacked sources in the different partitioning groups.
Moreover, having groups with a highly homogeneous objects content allows us to make sure that the resulting stacked spectra do not incorporate the signature of a significant mixing of physical properties (other than what could be caused by measurement uncertainties affecting the partitioning parameters), and it allows us to analyse galaxy properties derived from these stacks as a function of all the parameters involved in the partitioning.

\begin{figure}[ht]
   \centering
\includegraphics[width=0.47\textwidth]{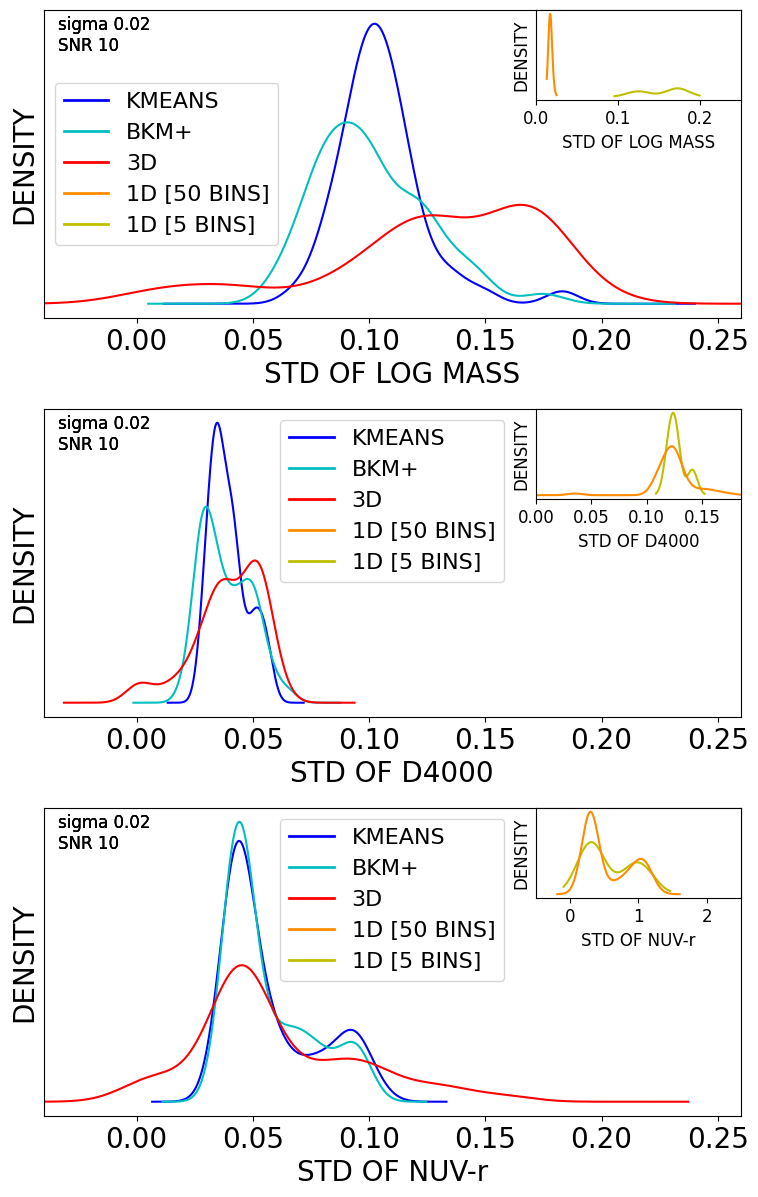}
\caption{Distribution of the standard deviation in the values of partitioning parameters log stellar mass, D4000, and rest-frame NUV-R colour, computed over the various partitioning groups, and represented via the KDE for each distribution, for a photometric accuracy of 0.02 mag. The KDEs obtained with different partitioning methods over a fixed set of simulated galaxies are shown with different colours, as indicated in each panel labels. The Gaussian smoothing involved in the KDE derivation can result in the KDE having non-zero amplitude for negative standard deviation values, while of course the real standard deviation measurements are all positive by definition. In the upper corner subplots are plotted two 1D distributions, one based on 5 bins partitioning and one based on 50 bins instead. The first one is meant to reproduce the situation often encountered in recent works in the literature, while the second is meant to provide for an easy comparison with the ML methods when the same numbers of partitions are used.}\label{kde_snr20}
\end{figure}

For these reasons we examined the performance of the different partitioning algorithms we tested in terms of the distribution of the number of objects per resulting group, and in terms of the residual scatter within each group for the three object properties that have been used to drive the partitioning itself. Since in our simulated dataset all individual spectra have the same S/N, we test here only the simpler scenario where the goal is to have equally populated partitioning groups.
In Fig. \ref{clusters_density} we show the variability of the number of galaxies within each partitioning group, based on our simulated galaxy sample, for a subset of the partitioning methods we have tested, in the case of relatively noisy input data (spectroscopic S/N = 10 and photometric accuracy of 0.02 mag).
As expected, both the BKM+ and KMeans algorithms produce exactly 50 groups, since the number of clusters is specified as an input parameter. However, the resulting group occupancies are markedly different. By construction, BKM+ generates an almost perfectly balanced partition, assigning essentially the same number of galaxies to each of the 50 groups. In contrast, KMeans produces groups with highly variable occupancies, ranging from approximately 70 to more than 300 galaxies per group.
The behaviour of the 3D binning approach is even more uneven. Although the underlying grid contains 125 possible cells, only 50 have been populated for this simulated sample. Among these, the occupancy spans an even wider range than for KMeans, from nearly empty bins to approximately 800 galaxies per bin. This large variance reflects the fact that the binning is entirely determined by the predefined grid rather than by an adaptive one, which could possibly better sample the distribution of galaxies in parameter space. We find that these qualitative trends are robust against changes in the quality of the input data. Varying the photometric and spectroscopic uncertainties produces only minor changes in the occupancy distributions, primarily showing fluctuations associated with the 3D binning method to become less pronounced for larger measurement uncertainties, as the increased scatter spreads galaxies more uniformly across the parameter space. Nevertheless, even in this case the occupancy distribution remains substantially more uneven than for KMeans, while BKM+ continues to provide an almost perfectly balanced partition.

To show which algorithms can best satisfy the requirement of producing partitioning groups that have a very homogeneous content, we show in Fig. \ref{kde_snr20} how the scatter in the values of the three partitioning parameters within each of the groups created by the different partitioning algorithms is distributed over the entire set of groups. Since the minute details of these distributions can change from one simulation to the next, as we are simulating only 10,000 galaxies, we have chosen to plot the kernel density estimate (KDE) for all the distributions, because of their greater stability, due to the Gaussian smoothing applied to the individual data points for each distribution.
It is clear from Fig. \ref{kde_snr20} that the best performing partitioning methods, in terms of the homogeneity of the galaxies within each group, are KMeans and BKM+, both of which produce consistently low values of the scatter for all three partitioning parameters. This result is expected, since both algorithms explicitly optimize the assignment of galaxies so as to minimize the  variance within the groups, while BKM+ additionally enforces a nearly uniform population of the resulting groups.
The 3D regular binning shows an intermediate performance. Its larger intra-group scatter cannot be explained solely by the broad variation in the number of galaxies populating the different cells (Fig. \ref{clusters_density}). Rather, it also reflects the intrinsic limitation of partitioning the parameter space using a fixed Cartesian grid. Such a predefined grid is not able to adapt to the actual distribution of galaxies, nor to the correlations among the physical parameters, with the consequence that physically similar objects may be separated into adjacent cells, while intrinsically different galaxies may be forced into the same bin. In contrast, KMeans and BKM+ naturally adapt the partition boundaries to the data distribution, producing more homogeneous groups even when the number of members is not strictly uniform.
The traditional 1D stellar-mass binning exhibits the largest scatter. This behaviour is primarily a consequence of its intentionally coarse partitioning, based on only five stellar-mass bins, adopted here as the reference case for comparison with the corresponding 3D regular grid and with typical partitioning numbers found in the literature. Such a coarse subdivision inevitably mixes together galaxies with different D4000 values and rest-frame colours, resulting in substantially broader distributions of the partitioning parameters within each group. 
To facilitate the comparison between the 1D and the ML partitioning methods, and to visualize the role that the number of bins plays in the 1D partitioning case, we added in Fig. \ref{kde_snr20} a 1D case obtained increasing the number of stellar mass bins to 50, the same number of bins adopted for the ML methods. This shows how binning in only one dimension allows for a decrease in the scatter per bin only for the feature involved, and not at all for the other features that are used for the ML partitioning methods. It is also important to notice that the reduced scatter observed in this 50 bins 1D partitioning case does not translate into some higher accuracy for the analysis of the 
galaxy sample, as the bin width (our simulated sample includes galaxies with a logarithmic stellar mass ranging from 9 to 11.5, and thus 50 bins result in a bin width of 0.05 dex), is significantly lower than the typical uncertainty in the stellar mass estimates, commonly placed around 0.15-0.20 dex. This result basically confirms the lack of accuracy associated with a 1D binning partitioning, irrespective of the number of bins being used.

\subsection{Star formation history reconstruction}
The ASTRAS package aim is to provide an easy and efficient recipe for partitioning a sample and creating stacked spectra for the resulting partitioning groups, and in the previous section we have quantified the statistical performance of the various partitioning algorithms we have considered. Nonetheless we consider it useful to provide one further demonstration that the adopted partitioning technique leads to highly informative stacking results, and we base this demonstration on the capability of correctly reconstructing the input SFH of the simulated galaxies based on SED fitting measurements carried out on the stacked spectra. Given the nature of the simulated early-type galaxy sample, we adopted a rather simple SED fitting procedure, which relies on a subset of nine Lick indices that sample the main early-type galaxy spectral features in the wavelength range from 3600 to 6000 \AA, and on a nearest neighbour search algorithm to associate the best fitting spectral template with each one of the stacked spectra (see Sect. \ref{sec_sedfit}).

\begin{figure}[ht]
        \centering
        \includegraphics[width=1\linewidth]{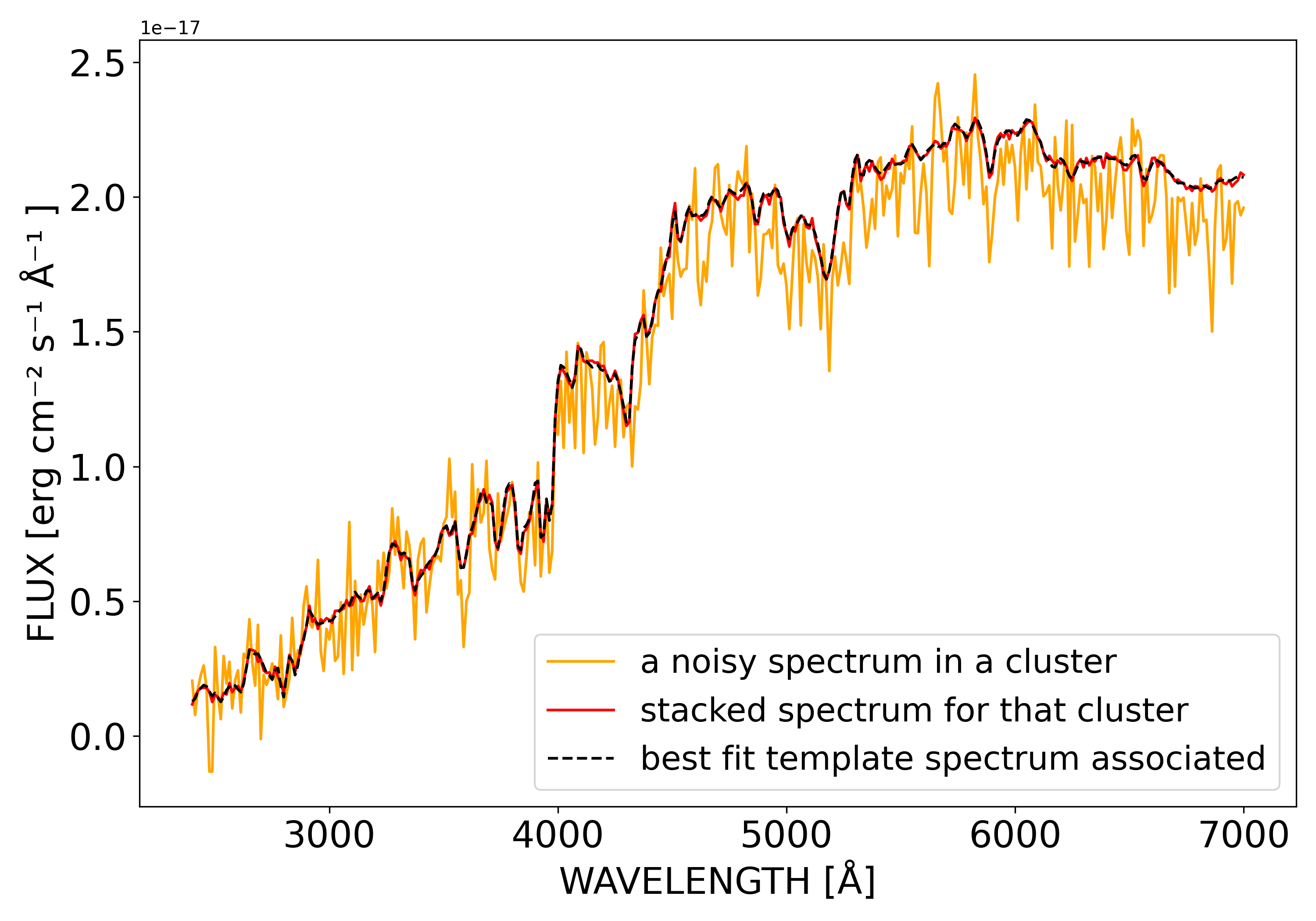}
        \caption{Spectra comparison. This plot shows the stacked spectrum for a specific partitioning group, populated with 200 galaxies, obtained through the BKM+ technique (red); a noisy spectrum pertaining to that group (orange); the best fit template identified with our SED fitting procedure (black), resampled to the same spectral resolution common to all individual and stacked spectra.}\label{compared_spectra}
\end{figure}

\begin{figure}[ht]
   \centering
\includegraphics[width=0.455\textwidth]{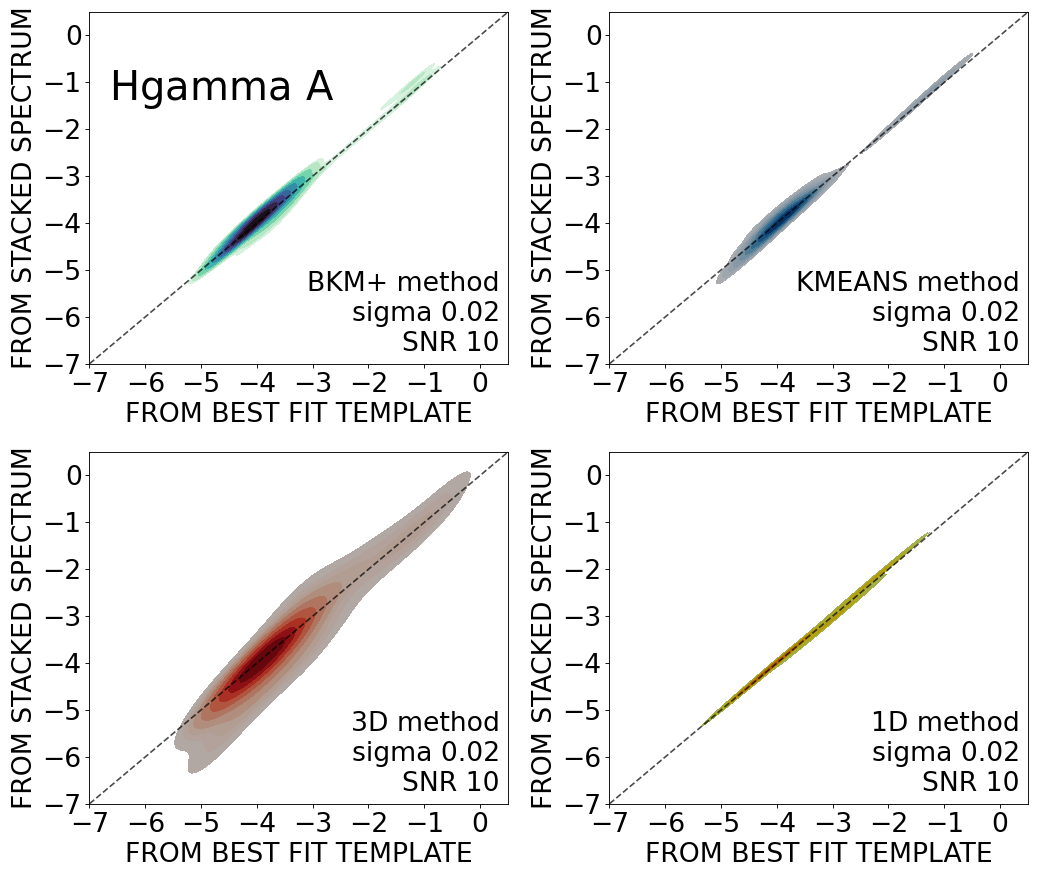}
\caption{Bi-dimensional KDE distribution of Lick index Hgamma A measurements, carried out on the stacked spectra and on their best fitting templates, here for the case with S/N=10 and photometric accuracy of 0.02 mag. Different panels show the results based on different partitioning methods. For each one of them, the darker the colour, the higher the KDE value. For the 1D stacking technique we only have 5 stacked spectra to analyse, and therefore the resulting very tight correlation can be considered somewhat artificial.}\label{Hgamma}
\end{figure}

To demonstrate that this relatively simple procedure is accurate enough for our purposes, we can compare the SED fitting results looking directly at the spectra, or instead via a set of comparisons for the Lick indices measurements. 
In Fig. \ref{compared_spectra} we present one example of the spectra comparison, by showing one noisy simulated spectrum for a galaxy in a random BKM+ partitioning group, together with the stacked spectrum obtained combining together all the noisy spectra for that same group, and with its best fitting template. The very good match between the stacked spectrum and the best fitting template in this case is quite obvious.

\begin{figure*}[ht]
   \centering
\includegraphics [width=0.85\textwidth, height=0.85\textwidth]{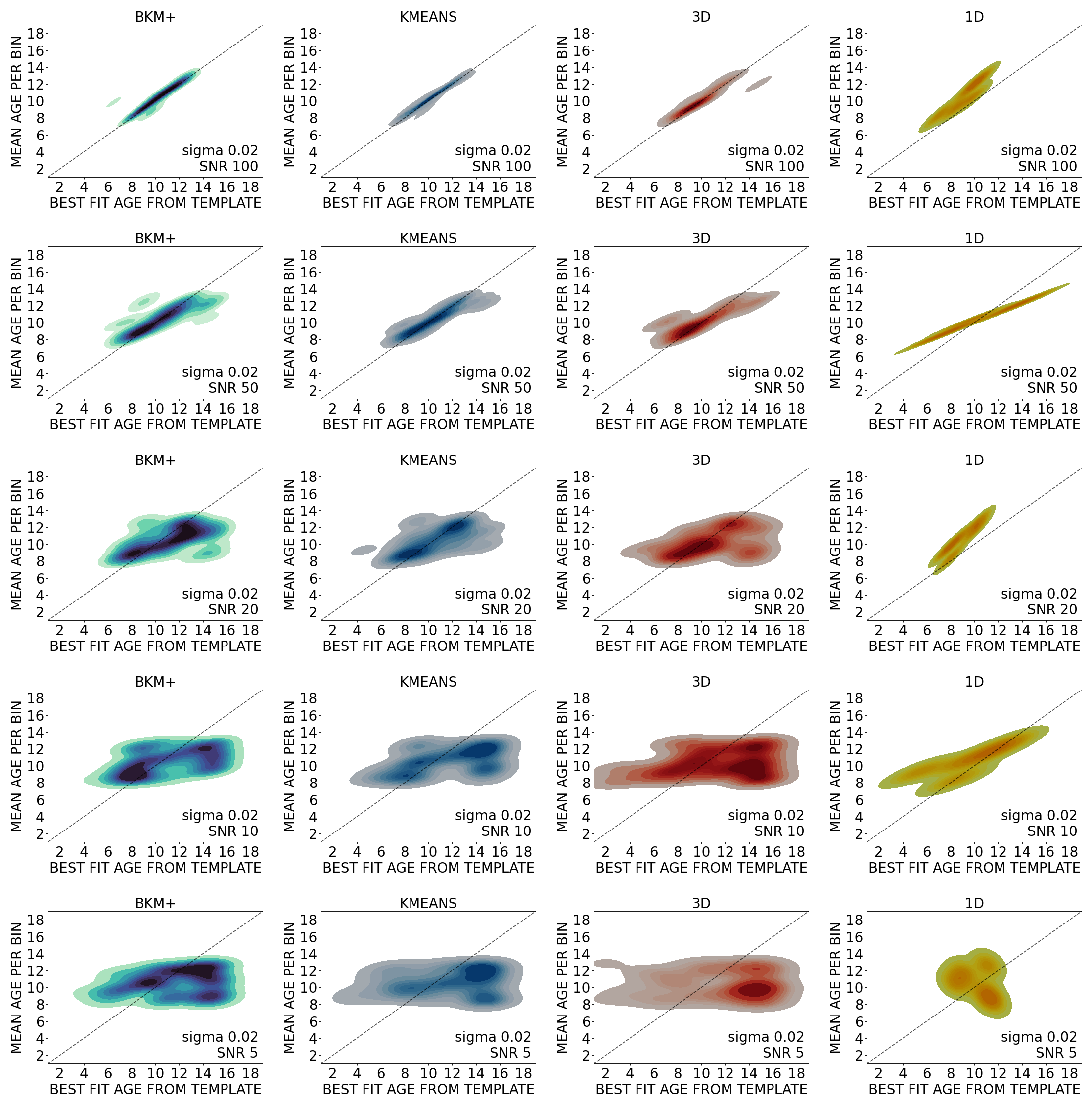}
\caption{Bi-dimensional KDE distribution of mean group age and best fitting template age values, obtained through ML methods and with the coarse 1D binning method, for different spectroscopic S/N values, and a fixed photometric uncertainty ‘sigma’ of 0.02 mag.  Different methods are shown in different columns and also using different colour palettes. For each of them, the darker the colour, the higher the KDE value. The 1D stacking technique used only five bins, and the corresponding KDE is rather coarse. For high S/N values a very good correlation between the mean age evaluated over each group and its best fit age is clearly visible.}\label{meanAge}
\end{figure*}

In Fig. \ref{Hgamma} instead we present one example of a Lick index measurements comparison, where we compare measurement carried out on each best fitting template with the ones carried out on the stacked spectra themselves for the Hgamma A index, by plotting the two-dimensional (2D) KDE distribution of the pairs of measurements. The distributions shown in the different panels are built separately based on the results obtained with four different partitioning algorithms, operating on the same set of simulated galaxies (individual spectra simulated with a S/N of 10, and photometric measurements simulated with an uncertainty of 0.02 mag). The comparison for all the remaining Lick indices shows very similar distributions. It is clear by looking at the extremely tight correlation visible in the figure that, in the presence of high-quality input data (say individual galaxy spectra with S/N$\geq$10, photometric measurements with uncertainty $\leq$0.02 mag), our SED fitting procedure provides an extremely good match between the best fitting templates and the stacked spectra, and can therefore be considered as adequate for our purpose of demonstrating the quality of the stacked spectra produced with ASTRAS. In this figure the simple 1D binning, which we consider too simplistic for any meaningful stacking analysis, seems to be paradoxically performing better than the other partitioning methods. This is the result of having a large number of objects within each 1D bin (see Fig. \ref{clusters_density}), and therefore creating a very high-S/N stacked spectrum for each bin. However we will see in the next figures how these high-S/N stacked spectra provide very limited information on the galaxy properties they are supposed to represent.

\begin{figure*}[ht]
   \centering
\includegraphics[width=0.85\textwidth, height=0.85\textwidth]{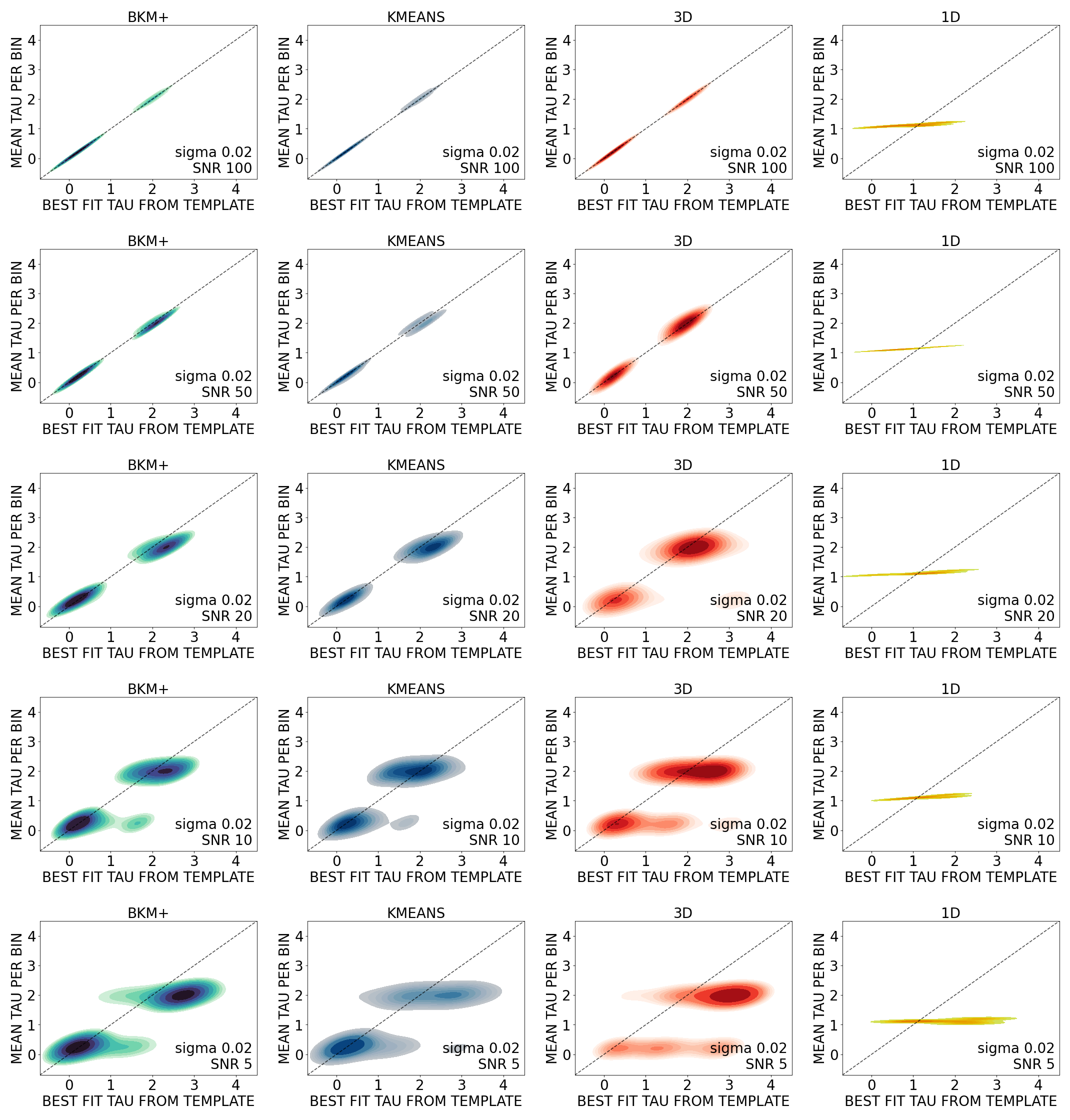}
\caption{Bi-dimensional KDE distribution of mean group tau and best fitting template tau values, obtained through ML methods and with the coarse 1D binning method. Different rows in the plot show the results obtained with spectra simulated using different spectroscopic S/N values, and a fixed photometric uncertainty ‘sigma’ of 0.02 mag. Columns refer to some of the analysed methods using different colours palettes: cyan, blue, red, black and yellow. For each of them, the darker the colour, the higher the bi-dimensional KDE value. While the traditional binning approach fails to discriminate between different tau values, ASTRAS algorithms, in particular adopting BKM+, overcome this limitation, providing a more detailed characterization of the simulated SFHs.}\label{meanTau}
\end{figure*}

Having demonstrated that our simplified SED fitting procedure is accurately matching best fitting templates to the set of stacked spectra created with ASTRAS, we proceed to analyse how effective is our capability of reconstructing the input SFH of the simulated galaxies. We do this by comparing the age and tau parameters associated with the best fitting templates (one for each partitioning group) with the mean values for these parameters computed averaging them over the set of simulated galaxies that are included in the corresponding partitioning group. Figure \ref{meanAge} shows the 2D KDE distribution of the age values comparison, where the different rows in the plot show results from the partitioning of simulated data with different S/N levels for the input spectroscopic data, while the different columns refer to results obtained using different partitioning methods. 
To allow for a completely unbiased evaluation of the scatter in the best-fit age estimates, we chose not to limit the age distribution of the templates to the cosmologically motivated limit of age $\leq$ 13.5 Gyr. This enables a scatter in age estimates of approximately 2.0 to 2.5 Gyr in the bottom row of the plot (individual input spectra with S/N = 5) to be readily observed. 
It emerges from the figure that, for high-quality input data (single-galaxy spectra with S/N $\geq$20), all the tested methods (BKM+, KMeans, 3D and even 1D binning) provide reasonably accurate age reconstructions, although the ML-based partitioning algorithms (KMeans and BKM+) consistently exhibit the tightest distributions. As the quality of the input data decreases (single-galaxy spectra with S/N $\leq$ 10), the scatter progressively increases for all methods. The somewhat larger scatter obtained with the 3D partitioning is a direct result of the groups it creates being intrinsically less homogeneous than those produced by KMeans and BKM+, as seen in Fig. \ref{kde_snr20}.

To quantify the variation in the scatter as a function of the input spectroscopic S/N, we report in Table \ref{scatterincrement}, for each S/N, the relative scatter in the age measurements with respect to the measured scatter when S/N$=$100, for the most extensively used ASTRAS algorithms. It is evident than ML methods and the 3D binning show a significant
rise of the noise as the input S/N dips below a value of approximately 20. In contrast, the 1D partitioning results seem more stable, but this is due to the fact that the scatter values are much larger right from the best case of S/N 100,
as the corresponding stacked spectra are obtained starting from galaxies harbouring a broader range of stellar populations. 
\begin{figure*}[ht]
   \centering
\includegraphics[width=0.77\textwidth, height=0.7\textwidth]{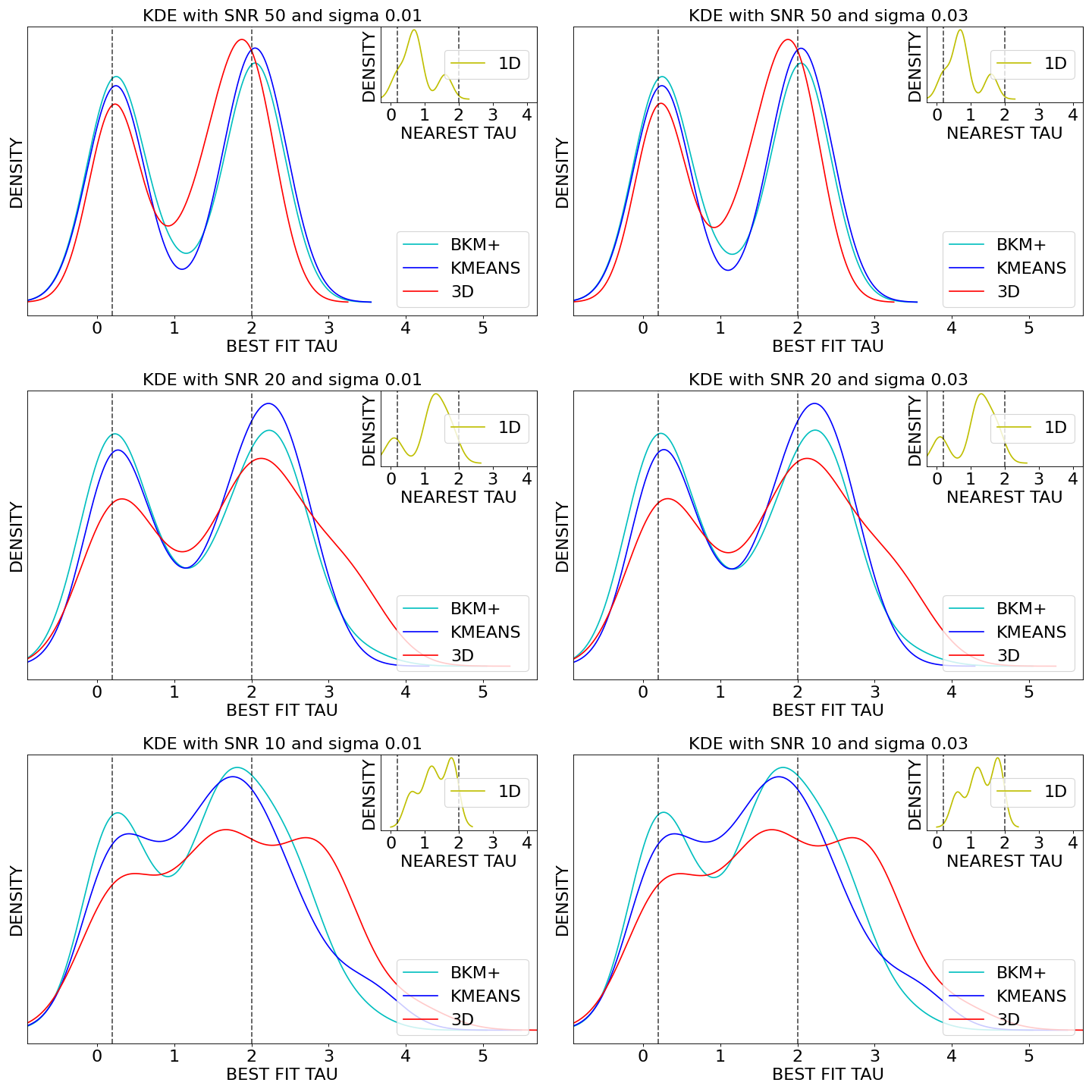}
\caption{KDE distribution of the best fitting template tau values, for different spectroscopic S/N values, and two different values of photometric uncertainty ‘sigma’. For all the ML method employed two main peaks are evident around tau values of 0.2 and 2.0 Gyr (the values assigned to the galaxies inside our mock catalogue), with relatively minor variations as the input data quality is reduced. The 1D coarse method has a significantly worse capability in discriminating between those two values, and rarely agrees with ML KDEs on where peaks are localized. }\label{KDE_nearestTau}
\end{figure*}
Unlike the age reconstruction, where all methods provide reasonably accurate results for high-quality data, the recovery of the bimodal tau distribution represents a much more stringent test of the partitioning strategy. Successfully preserving the two input populations requires not only high-S/N stacked spectra, but also partitioning groups that remain physically homogeneous. In this respect, the ML-based partitioning algorithms clearly outperform  traditional 1D binning, which systematically mixes galaxies belonging to the two SFH populations.
That is shown in detail in Fig. \ref{meanTau}, where we plot the 2D KDE distribution of the comparison of tau values, using the same overall structure as Fig. \ref{meanAge}. The same increase in the comparison scatter with decreasing input data quality already observed for the ages comparison is also visible in this figure, but it is also noticeable how the input tau bimodality is still identifiable in the SED fitting results even when the input data are of relatively low quality for all the partitioning methods, except for the traditional 1D binning, which fails dramatically to recover the input bimodality, even for the highest-quality simulated data.
Quantitative variations in the scatter of the tau measurements follow a very similar trend as the one observed for the age measurements listed in Table~\ref{scatterincrement}, but reaching larger absolute values in the scatter, as the tau parameter is notoriously more difficult to measure than galaxy age \citep[see for example][]{zibetti2024}.

\begin{table}
    \caption{Scatter increment in age reconstruction. }
    \label{scatterincrement}
   \centering
    \begin{tabular}{c|cccc}
        \toprule

        \textbf{S/N} & \textit{BKM+} & \textit{KMEANS}  & \textit{3D} & \textit{1D }\\
\midrule
         100&  1.0    & 1.0     & 1.0     & 1.0          \\
         50&   2.3    & 2.8     & 2.0     & 2.0        \\
         20&   3.8    & 5.6     & 3.9     & 1.1         \\
         10&   4.7    & 8.2     & 5.5     & 2.5          \\
         5&    5.5    & 10.2    & 6.1     & 3.6          \\ 
         \bottomrule
    \end{tabular}
    \tablefoot{Values of the scatter increment in the standard deviation of age over all the different S/N analysed, for each of the partitioning methods shown in Fig. \ref{meanAge}.}
\end{table}

The results from Fig. \ref{meanTau} are further summarized in Fig. \ref{KDE_nearestTau}, where we show the 1D KDE distribution of the best fitting template tau values for different values of the noise level associated with the simulated spectroscopic and photometric data considered in our simulations.  This figure clearly shows the presence of two prominent peaks in the tau distribution, localized around the input values of 0.2 and 2.0 Gyr, clearly recovered by all the ML-based partitioning methods employed in ASTRAS, 
 demonstrating that the stacking procedure successfully preserves the bimodal star formation history of the simulated galaxy population. Although the peaks become progressively broader as the quality of the input data decreases, they remain clearly identifiable, indicating that the partitioning strategy remains effective even in the presence of significant measurement uncertainties. In contrast, the traditional 1D stellar-mass binning fails to recover the input bimodality at any noise level. This confirms that its limitation is not driven by observational uncertainties, but rather by the intrinsic mixing of galaxies with different star formation histories within the same mass bins. Overall, these results highlight that the main advantage of the ASTRAS partitioning strategy is not simply to increase the S/N of the stacked spectra, but to ensure that each stacked spectrum remains representative of a physically homogeneous galaxy population, thereby preserving the underlying physical diversity of the sample throughout the stacking process.

\begin{figure}[ht]
    \centering
    \includegraphics[width=0.53\linewidth]{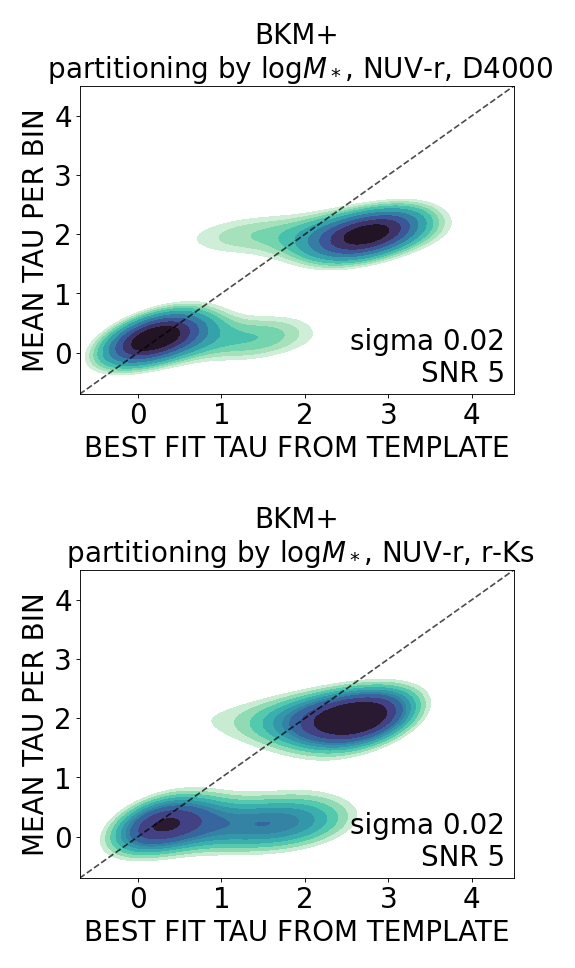}
    \caption{Comparison of the bi-dimensional KDE distribution of mean group tau and best fitting template tau values, for spectra simulated with S/N 5  and “sigma” referred to the photometric uncertainties in magnitudes, obtained using the BKM+ algorithm, with two different sets of three partitioning features. Adopting a 
    second rest-frame colour, instead of D4000 (strongly affected by the low spectra quality), for the partitioning 
    allows for a more reliable tau reconstruction in the case of low-S/N input spectra.} 
    \label{different_partitioning_features}
\end{figure}

The bottom row of Fig. \ref{meanTau} and Table \ref{scatterincrement} show that the recovery of the input star formation histories becomes progressively less accurate when the partitioning is performed using low-quality input data, as in the case of spectra with a S/N of 5, for which the D4000 measurements are significantly affected by noise. 
To better understand the origin of this degraded performance, in Fig. \ref{different_partitioning_features} we compare the tau reconstruction results obtained with the BKM+ partitioning when we use the noisy D4000 measurements (S/N of 5, same as in bottom row of Fig. \ref{meanAge}) or when we replace it with the rest-frame $r-Ks$ colour. The similarity between the two reconstructions shows that at these spectroscopic noise levels the partitioning efficiency is basically the same, a result of the D4000 parameter progressively loosing its 
capability of accurately summarize galaxy's stellar population properties due to the noise in its measurements. 
The rest-frame colour, which instead is not affected by the noise in the spectroscopic data, is therefore expected to become the best partitioning option for cases where S/N<5. This result, other than providing a practical guideline for future usage of the ASTRAS package, also demonstrates that the degradation observed at a low S/N is primarily driven by the uncertainty affecting the partitioning features rather than by the partitioning algorithm itself. This result further emphasizes that the performance of ASTRAS is fundamentally linked to the use of physically meaningful and reliably measured quantities to define the partitioning space.
More generally, it shows that ASTRAS can achieve an effective partitioning even when relying predominantly on accurate photometric observables. This is a particularly attractive feature for modern large extragalactic spectroscopic surveys, where the available spectra often have a relatively low S/N, while the accompanying multi-band photometry is typically of much higher quality. The possibility of combining robust photometric information with limited spectroscopic measurements to define physically homogeneous partitioning groups considerably broadens the applicability of the ASTRAS approach to current and future survey datasets.

\subsection{Pipeline runtime}
\begin{table}[ht]
\caption{Runtime table.}
 \label{Runtime_table}
    \centering
    \resizebox{\columnwidth}{!}{
    \begin{tabular}{lccccc}
        \toprule
        & \textbf{N BINS} & \textbf{PART.} & \textbf{STACK.} & \textbf{LICK EVAL.} & \textbf{SED FIT.} \\ 
        \midrule
        1D         & 5              & 5.889      & 0.067     & 0.014   & 0.035 \\
        3D         &125 ($5^3$)     & 17.085     & 0.078     & 0.116   & 0.039 \\
        KNN        &10000           & 0.343      & 17.363    & 28.699  & 1.144 \\
        KMEANS     &50              & 0.206      & 0.101     & 0.155   & 0.048 \\
        MINI BATCH & 50             & 0.022      & 0.099     & 0.168   & 0.047 \\
        BKM+       &50              & 1.729      & 0.094     & 0.141   & 0.038 \\
        SOM        &50              & 0.438      & 0.085     & 0.119   & 0.039 \\ \bottomrule
    \end{tabular}
    }
    \tablefoot{Runtimes are reported in seconds, for each algorithmic part of ASTRAS pipeline, for all the ML methods tested and for the traditional 1D and the 3D version. Abbreviations stay for ‘number of bins’, ‘partitioning’, ‘stacking’, ’Lick indices evaluation’, and ‘SED fitting’. The times refer to the processing of a 10,000 objects sample, excluding the generation of the simulated data and all the I/O operations. The run has been performed on a laptop with an ‘Intel Core i7 10th GEN’ processor, equipped with 16 GB of RAM.}
\end{table}
With the large spectroscopic datasets that some of the current surveys are producing, it becomes of some importance to adopt algorithms that can process large amounts of data very efficiently, in terms of the required computing time. For this reason we have dedicated some effort in analysing the performance of our pipeline, which is entirely Python-based, using Python's \texttt{time.perf\_counter()} function. The results of this timing effort are summarized in Table \ref{Runtime_table}, where the execution time for each algorithmic stage, in seconds, refers to a run on a 10,000 objects input catalogue, carried out on a standard laptop computer equipped with an ‘Intel Core i7 10th GEN’ CPU and 16 GB of RAM. All auxiliary operations in the pipeline, including the creation of the input catalogue, and all the I/O operations, are excluded from the timing. The large execution times for the simple binning partitioning (both the 1D and the 3D cases) reflect the lack of proper vectorization of these operations in our current implementation (it is well known that ‘for’ cycles in Python represent a very inefficient method to iterate over a dataset), whereas the poor performance of the nearest neighbour algorithm in the stacking, Lick indices evaluation, and SED fitting is the direct consequence of this algorithm creating one group of objects (and therefore one stacked spectrum) centered on each object in the input catalogue, and therefore having to deal with 200 times the number of groups analysed by the other ML algorithms. Variations in the execution time of the KMeans, MiniBatchKMeans, BKM+, and SOM algorithms in the stacking, Lick indices evaluation, and SED fitting stages, where both the number of partitioning groups and the code being run are always the same, provide an estimate of the uncertainties associate with our timing effort.

\section{Conclusions}
The main goal of this work is to present a new methodology to improve the usefulness of spectra stacking results, by providing an outline of a pipeline that takes advantage of ML algorithms to significantly improve the effectiveness of sample partitioning, while at the same time simplifying data handling, and keeping the time requirements of this handling within interactive data processing speed. 
First of all we confirm the risk that using too simple a binning schema to group astronomical objects into separate subsets before the spectra stacking step can lead to the creation of stacked spectra that do not sample effectively the range of properties that are present in the input sample. If the sample size is large enough to make multi-dimensional partitioning possible, it is always better to use a set of properties that can differentiate the objects in the sample (in our example, the galaxies' star formation histories) to drive the partitioning. In this work we have demonstrated this statement by using stellar mass, D4000, and rest-frame colour to partition a simulated sample of early-type galaxies, prior to using the stacked spectra resulting from the partitioning to obtain an accurate reconstruction of the simulated star formation histories.  In the choice between simple multi-dimensional binning and more sophisticated ML partitioning algorithms, we demonstrate that both KMeans and BKM+ methods offer solid improvements over simple 1D and 3D partitioning strategies. KMeans has the advantage of being faster than BKM+ for partitioning, while the latter is able to create groups of roughly equal occupancy. While these two methods are largely comparable, BKM+ should be preferred because of its ability to produce partitioning groups with either a constant number of members (as shown in Fig. \ref{clusters_density}) or a number that is completely under user control. This property is of paramount importance whenever the capability of keeping under control S/N variations in the stacked spectra is needed, to facilitate the comparison of spectral measurements carried out on them. Both algorithms produce groups with minimal scatter of properties (as shown in Fig. \ref{kde_snr20}), and therefore offer the opportunity to study variations in galaxy properties as a function of the partitioning parameters with optimal resolution, and both are computationally fast, allowing for multiple partitioning runs in almost real time on a standard workstation, without the need to move the task to distributed multi-core and multi-node computing systems.
As far as the reconstruction of galaxy properties, and primarily their star formation histories, our work demonstrates that creating stacked spectra starting from groups of some 200 galaxies should be enough to provide a characterization of the star formation timescales for the specific galaxies with an uncertainty of less than 1.0 Gyr, as long as each observed spectrum that goes into the stacking process has a S/N $\geq$ 5, and also the available photometric data has a similar high quality. Of course the distribution of star formation timescales in our simulated galaxy sample is extremely simplified, but the scatter in the reconstructed tau distribution that is shown in Fig. \ref{KDE_nearestTau} clearly shows that the scatter associated with the two peaks in the reconstructed tau distribution is definitely less than 0.5 Gyr.
Because of these considerations, we believe our ASTRAS package to be an innovative and powerful tool to improve the performance of spectroscopic data analysis, allowing for a very efficient creation of galaxy groups and the resulting stacked spectra. This in turns allows for the exploration of galaxy properties with a significant higher resolution than what is obtained using traditional binning methods normally adopted in spectroscopic survey work. In conclusion, due to the strengths of the method we proposed, we suggest considering ASTRAS as an important tool to perform the data analysis within the big spectroscopic survey context, as in the MOONRISE, Euclid, Roman surveys, or with the proposed Wide-Field Spectroscopic Telescope\footnote{see \url{https://wstelescope.eu}}.

\begin{acknowledgements}
       Micol Rossati is grateful to Professor Marco Landoni (INAF / Università degli Studi dell'Insubria) for introducing her to the fundamentals of ML and for the valuable discussions, insights and review of the draft, which helped refine this manuscript, and Professor Francesco Haardt (Università degli Studi dell'Insubria) for precious comments. She wishes to thank the "Summer School for Astrostatistics in Crete 2025" for providing valuable training on most of the unsupervised ML statistical methods adopted in this work. This work has been supported in part by Bando Ricerca Fondamentale INAF 2023, Mini-grant ''Enhancing our understanding of galaxy evolution with improved SED fitting software" , and by the ELSA project, with grant agreement number 101135203 funded by the European Union.
\end{acknowledgements}

\bibliographystyle{aa}
\bibliography{bibliografia}

\end{document}